\documentclass[conference]{IEEEtran}
\IEEEoverridecommandlockouts
\usepackage{cite}
\usepackage{amsmath,amssymb,amsfonts}
\usepackage{algorithmic}
\usepackage{graphicx}
\usepackage{textcomp}
\usepackage{xcolor}
\usepackage{cite}
\usepackage{listings}
\usepackage{amsmath}
\usepackage{amsthm}
\usepackage{amssymb}
\usepackage{graphicx}
\usepackage{multirow}
\usepackage{color}
\usepackage{soul}
\usepackage{url}
\newtheorem{remark}{Remark}

\def\BibTeX{{\rm B\kern-.05em{\sc i\kern-.025em b}\kern-.08em
    T\kern-.1667em\lower.7ex\hbox{E}\kern-.125emX}}
\usepackage{amsmath,amssymb,amsfonts}
\usepackage{graphicx}
\usepackage{booktabs}
\usepackage{textcomp}
\usepackage{xcolor}
\usepackage{cite}
\usepackage{url}
\usepackage{tikz}
\usetikzlibrary{arrows.meta}

\begin{document}

\title{FED-HELM: Federated Identification of Harmonic Load Models from Grid-Edge Waveform Sensors\\
\thanks{This work was supported by the Sensors and Data Analytics Program of the U.S. DOE Office of Electricity, under Contract No. DE-AC05-76RL01830. The authors acknowledge discussions and collaboration with Pecan Street Inc. for data collection.}}
\author{\IEEEauthorblockN{Bhaskar Mitra and Soumya Kundu}
\IEEEauthorblockA{Electricity Infrastructure and Buildings Division\\ Pacific Northwest National Laboratory, Richland, WA 99354, USA\\
Email: \{bhaskar.mitra, soumya.kundu\}@pnnl.gov} \and
\IEEEauthorblockN{Stephen A. Mock}
\IEEEauthorblockA{Pecan Street Inc. \\
Austin, TX 78723, USA \\
Email: smock@pecanstreet.org}}

\maketitle

\begin{abstract}

Continual harmonic load models based on the frequency-coupling matrix (FCM)
can be identified on edge devices from point-on-wave measurements, but a
single meter observes little variation in supply-voltage distortion, so the
voltage-dependent part of the model is weakly identifiable, and pooling raw
waveforms across customers raises bandwidth, privacy, and data-ownership
concerns. This paper presents FED-HELM, a federated framework that pools
voltage excitation across sites without moving waveforms. Because FCM
identification is linear least squares, each site uploads only the sufficient
statistics of its local regression, and the server's closed-form solution
equals the centralized estimate in a single round with a fixed uplink of
3.2~kB per site. Site-specific base currents, exponential forgetting, and
regularization preserve this property, and the server can monitor
identifiability from the pooled statistics alone. A 30-round field study on
two residential sites shows that phase referencing, current-transformer
polarity checks, per-site base currents, and short memory raise the median
next-round accuracy from 18\% and below zero to 80\% and 84\%. 
\end{abstract}


\section{Introduction}
Distribution loads are shifting from linear devices to power-electronic
equipment such as electric vehicle (EV) chargers, photovoltaic (PV)
inverters, variable-speed heat pumps, and data-center
loads~\cite{epri2026powering,grady2012understanding}. Their spectrally rich
currents interact with network impedance to produce voltage
harmonics, which accelerate transformer aging and
create resonance risk~\cite{mcbee2014evaluating,mitra2023analyzing,peerzada2024impact}.
Power-quality meters report indices such as total harmonic distortion
(THD)~\cite{ferrero2020pq} but not how a load's harmonic current
responds to its supply voltage. The frequency-coupling matrix (FCM), or
crossed-frequency admittance matrix~\cite{fauri1997harmonic}, captures this
response, including the coupling between harmonic orders that is typical of
rectifier front-ends. FCMs derived from simulation or laboratory
tests~\cite{lennerhag2020stochastic,singhal2022harmonic}
seldom reflect the loads in service. The framework discussed in~\cite{mitra2026helm} therefore identifies FCMs continually from point-on-wave (PoW) data on a Raspberry Pi at the
meter, transmitting only model parameters and reducing upstream data by
99.6\%.

However, the HELM framework in~\cite{mitra2026helm} produces one model per site. A single meter observes a narrow
range of voltage excitation, and studies such as harmonic power flow consider
many customers~\cite{lennerhag2020stochastic}. Pooling PoW data from many
homes is costly and raises privacy concerns, because such data may reveal
appliance usage patterns~\cite{hart1992nonintrusive}. Federated learning (FL) trains
a shared model while data stay on the devices~\cite{mcmahan2017communication},
and has been applied to load forecasting~\cite{taik2020electrical} and
consumer characterization~\cite{wang2021electricity}. These applications use
federated averaging (FedAvg) of neural-network weights, which is iterative,
approximate, and sensitive to non-identically distributed client
data~\cite{li2020federated}, the normal condition across
homes. FCM identification, by contrast, is linear least squares, its normal
equations depend on the data only through two matrices that are additive
across sites, a property also used for secure distributed
regression~\cite{karr2005secure}. Summing them recovers the centralized
estimate exactly in one round, with a payload independent of the number of
snapshots, and is compatible with secure
aggregation~\cite{bonawitz2017practical}.

This paper presents FED-HELM, which extends the HELM framework~\cite{mitra2026helm} to federated
identification. The main contributions are as follows:
\begin{enumerate}
    \item \textbf{Federated FCM identification:} Exploiting the
    additivity of the normal~\cite{karr2005secure}, clients share only the sufficient
    statistics of their local regressions, never waveforms or phasors. This lets
    the server pool voltage excitation across sites, which no single meter
    provides, while matching centralized least squares exactly, and lets it
    assess identifiability from the pooled statistics without seeing any data.
    \item \textbf{Per-site base currents and recursive updating:} A shared
    FCM with site-specific base currents, exponential forgetting, and
    Tikhonov regularization~\cite{haykin2014adaptive}, each of which
    preserves exactness and keeps the uplink at a fixed size.
    \item \textbf{Field study on residential sites:} An open implementation
    on the Flower framework~\cite{beutel2020flower}, evaluated on two
    homes. The study identifies the corrections needed in practice
    (phase alignment, current-transformer polarity, per-site base currents,
    and short memory under appliance switching) and compares FED-HELM with
    local-only and constant-current baselines.
\end{enumerate}
The rest of the paper is organized as follows. Section~\ref{sec2} reviews the FCM
load model, Section~\ref{sec:fedhelm} formulates FED-HELM, Section~\ref{sec:impl} describes its
implementation, Section~\ref{sec:results} presents the field results, and Section~\ref{sec:conclusion} concludes with major findings and future work.

\section{Frequency-Coupled Harmonic Load Model}\label{sec2}

\subsection{FCM: Background}
Following~\cite{singhal2022harmonic}, each harmonic current drawn by the load
is represented as the sum of a voltage-independent injection and a weighted
superposition of all supply-voltage harmonics:
\begin{align}\label{eq:FCM}
    I_h = i_{0,h} + \sum_{k=1}^{H} Y_{h,k} V_k, \qquad h = 1,\dots,H,
\end{align}
where $V_k$ is the phasor of the $k$-th voltage harmonic, $I_h$ is the phasor
of the $h$-th current harmonic, and $H$ is the highest harmonic order retained.
The term $i_{0,h}$ is the part of $I_h$ that does not depend on the supply
voltage, and the admittance $Y_{h,k}$ maps the $k$-th voltage harmonic onto the
$h$-th current harmonic. Diagonal entries ($k=h$) describe the direct response
at each order, while off-diagonal entries ($k\neq h$) capture the
cross-frequency coupling typical of converter-interfaced loads. Stacking all
orders gives the compact form $\mathbf{I} = \mathbf{i}_0 + \mathbf{Y}\mathbf{V}$,
where $\mathbf{Y}\in\mathbb{C}^{H\times H}$ is the FCM. Identifying the load
model therefore amounts to estimating the $H$ base-current phasors $i_{0,h}$
and the $H^2$ admittances $Y_{h,k}$.

\subsection{Snapshot-Based Least-Squares Identification}
The FCM is identified from $N$ short point-on-wave snapshots of the load
voltage and current. Each snapshot spans three fundamental cycles (50~ms at
60~Hz), and a discrete Fourier transform yields the phasors $V_k^{(n)}$ and
$I_h^{(n)}$ of snapshot $n$ at the frequency bins nearest $h f_0$. Because
snapshots start at arbitrary instants, a time offset $\tau$ rotates the
$h$-th phasor by $e^{-jh\omega_0\tau}$. Each snapshot is therefore referenced
to its own fundamental voltage angle $\theta_1^{(n)}=\angle V_1^{(n)}$:
\begin{align}\label{eq:phaseref}
    V_h^{(n)} \leftarrow V_h^{(n)} e^{-jh\theta_1^{(n)}}, \qquad
    I_h^{(n)} \leftarrow I_h^{(n)} e^{-jh\theta_1^{(n)}} .
\end{align}
Without this step, the base current and the cross-frequency terms of
\eqref{eq:FCM} are not consistent across snapshots. Writing \eqref{eq:FCM}
for all $N$ snapshots gives the matrix regression
\begin{align}\label{eq:regression}
    \mathbf{B} = \mathbf{A}\mathbf{W} + \mathbf{E},
\end{align}
with
\begin{equation}\label{eq:ABW}
\begin{gathered}
\mathbf{A} = \begin{bmatrix}
    1 & V_1^{(1)} & \cdots & V_H^{(1)} \\
    \vdots & \vdots & \ddots & \vdots \\
    1 & V_1^{(N)} & \cdots & V_H^{(N)}
\end{bmatrix}\!, \;\;
\mathbf{B} = \begin{bmatrix}
    I_1^{(1)} & \cdots & I_H^{(1)} \\
    \vdots & \ddots & \vdots \\
    I_1^{(N)} & \cdots & I_H^{(N)}
\end{bmatrix}\!, \\[4pt]
\mathbf{W} = \begin{bmatrix}
    \mathbf{i}_0^{\mathsf{T}} \\ \mathbf{Y}^{\mathsf{T}}
\end{bmatrix}\!,
\end{gathered}
\end{equation}
where $\mathbf{A}\in\mathbb{C}^{N\times(H+1)}$ is the regressor matrix, whose
leading column of ones carries the base current;
$\mathbf{B}\in\mathbb{C}^{N\times H}$ collects the current phasors;
$\mathbf{W}\in\mathbb{C}^{(H+1)\times H}$ stacks the unknowns; and
$\mathbf{E}$ is the residual due to measurement noise and unmodeled behavior.
Column $h$ of $\mathbf{W}$ contains $i_{0,h}$ and the $h$-th row of
$\mathbf{Y}$, so \eqref{eq:regression} decouples into $H$ regressions that
share the same regressor matrix $\mathbf{A}$. The least-squares estimate is
\begin{align}\label{eq:LS}
    \hat{\mathbf{W}}
    = \arg\min_{\mathbf{W}} \left\lVert \mathbf{A}\mathbf{W}-\mathbf{B} \right\rVert_F^2
    = \left(\mathbf{A}^{\mathsf{H}}\mathbf{A}\right)^{-1}\mathbf{A}^{\mathsf{H}}\mathbf{B},
\end{align}
where $(\cdot)^{\mathsf{H}}$ denotes the conjugate transpose. A unique
solution requires $\mathbf{A}$ to have full column rank, that is, at least
$N \geq H+1$ snapshots whose voltage harmonic spectra vary sufficiently.
Because this variation comes only from natural fluctuations in background
distortion, the condition number of $\mathbf{A}^{\mathsf{H}}\mathbf{A}$, after
scaling its columns to unit norm, serves as a practical measure of
identifiability. Notably, \eqref{eq:LS} depends on the measurements only
through $\mathbf{A}^{\mathsf{H}}\mathbf{A}$ and
$\mathbf{A}^{\mathsf{H}}\mathbf{B}$, a property discussed in
Section~\ref{sec:fedhelm}.
\vspace{-1.0em}
\subsection{Accuracy Metric}
The architecture in~\cite{mitra2026helm} solves \eqref{eq:LS} on an edge device from an
eGauge meter sampled at about 2.4~kHz and scores each model on held-out
snapshots with the harmonic current accuracy
\begin{align}\label{eq:accuracy}
    A_I = \left(1 - \sqrt{\frac{\sum_{h=1}^{H}\lvert I_h - \hat{I}_h\rvert^2}
                             {\sum_{h=1}^{H}\lvert I_h\rvert^2}}\right)\times 100\%,
\end{align}
where $\hat{I}_h$ is the current predicted by \eqref{eq:FCM} and the sums run
over all validation snapshots. FED-HELM keeps this edge processing and
metric, and changes what leaves the device and how the server combines it.

\section{FED-HELM: Federated FCM Identification}\label{sec:fedhelm}
FED-HELM coordinates $K$ clients through a single server, where each client
is a metering site equipped with an edge device running the HELM pipeline.
Because \eqref{eq:LS} depends on the data only through two matrix products,
a model shared across sites can be computed exactly without moving any
waveform data off the sites.

\subsection{Problem Setup}
Client $k$ holds $N_k$ phase-referenced snapshots, arranged as in
\eqref{eq:ABW} into $\mathbf{A}_k\in\mathbb{C}^{N_k\times(H+1)}$ and
$\mathbf{B}_k\in\mathbb{C}^{N_k\times H}$. If all data could be pooled, the
shared FCM would be the centralized estimate
\begin{align}\label{eq:centralized}
    \hat{\mathbf{W}}_{\mathrm{cen}}
    = \arg\min_{\mathbf{W}} \sum_{k=1}^{K}
      \left\lVert \mathbf{A}_k\mathbf{W}-\mathbf{B}_k \right\rVert_F^2 .
\end{align}
Pooling, however, would require each site to stream point-on-wave data or
per-snapshot phasors to the server. FED-HELM instead requires that these
quantities never leave the edge device.

\subsection{Sufficient Statistics and Exact Aggregation}
In each round, client $k$ computes the local statistics
\begin{align}\label{eq:suffstats}
    \mathbf{C}_k = \mathbf{A}_k^{\mathsf{H}}\mathbf{A}_k
        \in\mathbb{C}^{(H+1)\times(H+1)}, \;\;
    \mathbf{D}_k = \mathbf{A}_k^{\mathsf{H}}\mathbf{B}_k
        \in\mathbb{C}^{(H+1)\times H},
\end{align}
and transmits only $\mathbf{C}_k$, $\mathbf{D}_k$, and $N_k$. The server
forms the global estimate
\begin{align}\label{eq:Wglob}
    \mathbf{W}_{\mathrm{glob}}
    = \Big(\sum_{k=1}^{K}\mathbf{C}_k\Big)^{-1}\sum_{k=1}^{K}\mathbf{D}_k .
\end{align}
\begin{remark}
If $\sum_{k}\mathbf{C}_k$ is nonsingular, then
$\mathbf{W}_{\mathrm{glob}} = \hat{\mathbf{W}}_{\mathrm{cen}}$.

\textit{Proof:} Let $\mathbf{A} = [\mathbf{A}_1^{\mathsf{T}}, \dots,
\mathbf{A}_K^{\mathsf{T}}]^{\mathsf{T}}$ and define $\mathbf{B}$ likewise.
By block multiplication, $\mathbf{A}^{\mathsf{H}}\mathbf{A} = \sum_k
\mathbf{C}_k$ and $\mathbf{A}^{\mathsf{H}}\mathbf{B} = \sum_k \mathbf{D}_k$,
and \eqref{eq:centralized} equals $\lVert\mathbf{A}\mathbf{W}-\mathbf{B}
\rVert_F^2$. Substituting into \eqref{eq:LS} yields \eqref{eq:Wglob}.
\end{remark} 
By contrast, averaging local estimates $\mathbf{C}_k^{-1}\mathbf{D}_k$, as
in FedAvg~\cite{mcmahan2017communication}, recovers
$\hat{\mathbf{W}}_{\mathrm{cen}}$ only if every site sees statistically
identical voltage excitation. Moreover, \eqref{eq:Wglob} needs only the
\emph{sum} of the $\mathbf{C}_k$ to be well conditioned, so excitation from
different sites combines.

\subsection{Per-Site Base Currents}
The base current reflects which appliances are running and therefore differs
between homes, whereas $\mathbf{Y}$ describes how the connected electronics
respond to voltage distortion. FED-HELM therefore supports a model with a
shared $\mathbf{Y}$ and a site-specific $\mathbf{i}_{0,k}$. Let
$\mathbf{V}_k$ denote the voltage columns of $\mathbf{A}_k$, and let
$\bar{\mathbf{v}}_k$ and $\bar{\mathbf{b}}_k$ be the column means of
$\mathbf{V}_k$ and $\mathbf{B}_k$. Client $k$ sends the centered statistics
\begin{align}\label{eq:centered}
\begin{split}
    \tilde{\mathbf{C}}_k &= \mathbf{V}_k^{\mathsf{H}}\mathbf{V}_k
        - N_k\,\bar{\mathbf{v}}_k^{\mathsf{H}}\bar{\mathbf{v}}_k, \\
    \tilde{\mathbf{D}}_k &= \mathbf{V}_k^{\mathsf{H}}\mathbf{B}_k
        - N_k\,\bar{\mathbf{v}}_k^{\mathsf{H}}\bar{\mathbf{b}}_k ,
\end{split}
\end{align}
both in $\mathbb{C}^{H\times H}$. The server computes
$\mathbf{Y}^{\mathsf{T}} = (\sum_k\tilde{\mathbf{C}}_k)^{-1}\sum_k\tilde{\mathbf{D}}_k$,
and each client recovers its base current locally as
$\mathbf{i}_{0,k}^{\mathsf{T}} = \bar{\mathbf{b}}_k - \bar{\mathbf{v}}_k\mathbf{Y}^{\mathsf{T}}$.
By the same argument as Remark~1, this equals centralized least squares
with one intercept per site (a fixed-effects regression), and the uplink
shrinks to $2H^2$ real values for each matrix. The site means never leave
the client.

\subsection{Federated Recursive Least Squares with Forgetting}
Load composition changes over minutes (appliance cycling) as well as hours
and seasons, so the statistics are accumulated with exponential forgetting:
\begin{align}\label{eq:recursive}
\begin{split}
    \mathbf{C}^{\mathrm{acc}}_t &= \lambda\,\mathbf{C}^{\mathrm{acc}}_{t-1}
        + \textstyle\sum_{k}\mathbf{C}_k(t), \\
    \mathbf{D}^{\mathrm{acc}}_t &= \lambda\,\mathbf{D}^{\mathrm{acc}}_{t-1}
        + \textstyle\sum_{k}\mathbf{D}_k(t), \\
    \mathbf{W}_t &= \left(\mathbf{C}^{\mathrm{acc}}_t + \alpha\mathbf{I}\right)^{-1}
        \mathbf{D}^{\mathrm{acc}}_t ,
\end{split}
\end{align}
where $t$ indexes communication rounds, $\lambda\in[0,1]$ is the forgetting
factor, and $\alpha\geq 0$ is a Tikhonov regularization
weight~\cite{haykin2014adaptive}. Extending the argument of Remark~1,
$\mathbf{W}_t$ is the exact minimizer of
\begin{align}\label{eq:cost}
    J_t(\mathbf{W}) = \sum_{s=1}^{t}\lambda^{t-s}\sum_{k=1}^{K}
        \left\lVert \mathbf{A}_k(s)\mathbf{W}-\mathbf{B}_k(s) \right\rVert_F^2
        + \alpha\lVert\mathbf{W}\rVert_F^2 .
\end{align}
For $\lambda = 1$ and $\alpha = 0$, $\mathbf{W}_t$ is the pooled centralized
estimate over all rounds; $\lambda < 1$ gives an effective memory of about
$1/(1-\lambda)$ rounds; and $\lambda=0$ uses the current round only. With
per-site base currents, clients apply the same discounting to their local
sums before centering. Because the intercept and the fundamental and harmonic
voltages differ by orders of magnitude, \eqref{eq:recursive} is solved after
scaling the columns of $\mathbf{C}^{\mathrm{acc}}_t$ to unit norm, with
$\alpha$ applied in scaled coordinates; the server logs the scaled condition
number in every round.

\subsection{Communication, Privacy, and Round Protocol}
Each client uploads $2(H+1)(2H+1)$ real values per round, or 462 values
(3.7~kB) for $H=10$, independent of $N_k$, whereas raw streaming grows
linearly with $N_k$. The statistics are unchanged when $\mathbf{A}_k$ and
$\mathbf{B}_k$ are both left-multiplied by any unitary matrix, so no
individual snapshot can be reconstructed from them, although second-order
moments such as average harmonic power are revealed. Because the server needs
only sums, secure aggregation~\cite{bonawitz2017practical} can hide
individual contributions without affecting Remark~1.

In each round, clients capture $N_k$ snapshots, apply \eqref{eq:phaseref},
update their discounted local sums, and send \eqref{eq:suffstats} or
\eqref{eq:centered}; the server updates \eqref{eq:recursive}, solves for
$\mathbf{W}_t$, and broadcasts it, and clients validate it on new data with
\eqref{eq:accuracy}. Clients also flag a service whose fundamental power is
persistently negative without on-site generation, a sign of reversed
current-transformer (CT) polarity.

\vspace{-1.0em}

\section{Implementation}\label{sec:impl}

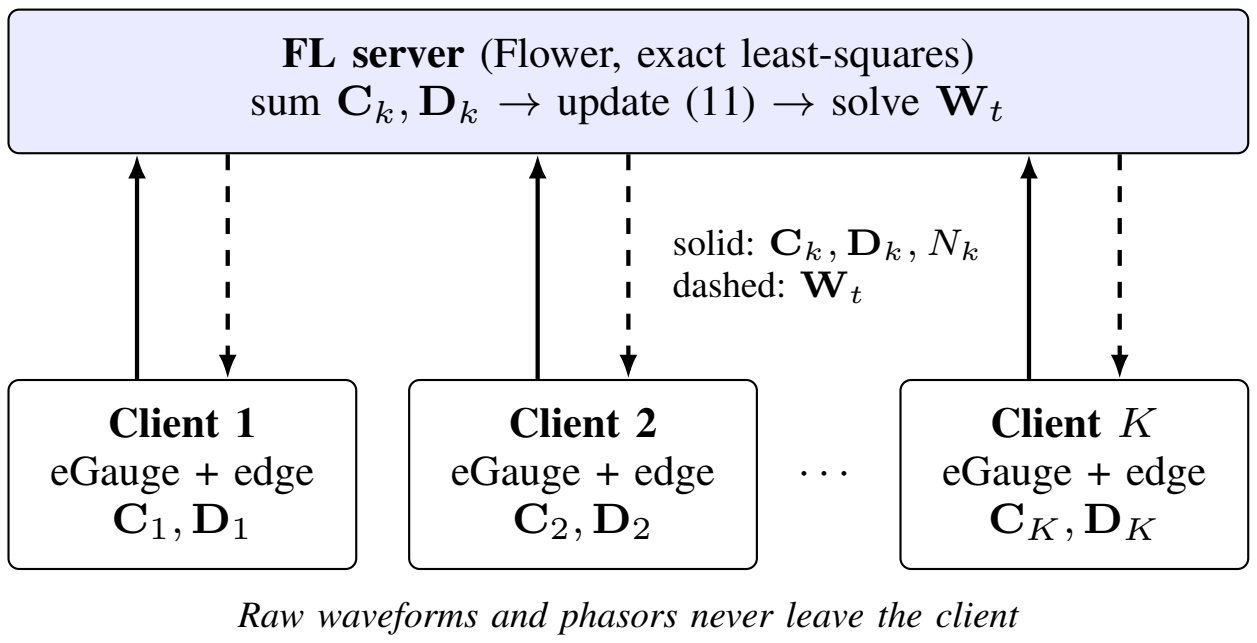
\begin{figure}[t]
\centering
\begin{tikzpicture}[
  font=\footnotesize,
  srv/.style={draw, rounded corners=2pt, fill=blue!8, minimum width=8.2cm,
              minimum height=0.95cm, align=center},
  cli/.style={draw, rounded corners=2pt, minimum width=2.3cm,
              minimum height=1.25cm, align=center},
  up/.style={-{Latex[length=1.6mm]}, thick},
  down/.style={-{Latex[length=1.6mm]}, thick, dashed},
]
\node[srv] (S) at (0,2.6)
  {\textbf{FL server} (Flower, exact least-squares)\\
   sum $\mathbf{C}_k,\mathbf{D}_k$ $\rightarrow$ update \eqref{eq:recursive}
   $\rightarrow$ solve $\mathbf{W}_t$};
\node[cli] (C1) at (-2.95,0) {\textbf{Client 1}\\ eGauge + edge\\ $\mathbf{C}_1,\mathbf{D}_1$};
\node[cli] (C2) at (-0.30,0) {\textbf{Client 2}\\ eGauge + edge\\ $\mathbf{C}_2,\mathbf{D}_2$};
\node at (1.32,0) {$\cdots$};
\node[cli] (CK) at (2.95,0) {\textbf{Client $K$}\\ eGauge + edge\\ $\mathbf{C}_K,\mathbf{D}_K$};
\foreach \c in {C1,C2,CK}{
  \draw[up]   ([xshift=-3mm]\c.north) -- ([xshift=-3mm]\c.north |- S.south);
  \draw[down] ([xshift= 3mm]\c.north |- S.south) -- ([xshift=3mm]\c.north);
}
\node[font=\scriptsize, align=left] at (1.32,1.38)
  {solid: $\mathbf{C}_k,\mathbf{D}_k,N_k$\\ dashed: $\mathbf{W}_t$};
\node[font=\scriptsize\itshape] at (0,-0.95)
  {Raw waveforms and phasors never leave the client};
\end{tikzpicture}
\caption{FED-HELM architecture. Clients upload only the sufficient
statistics; the server returns the global model
$\mathbf{W}_t$.}
\label{fig:arch}
\end{figure}

Fig.~\ref{fig:arch} shows the architecture. The server is a custom
strategy for the open-source Flower framework~\cite{beutel2020flower} that
replaces FedAvg with \eqref{eq:Wglob}--\eqref{eq:recursive}. Complex matrices
travel as separate real and imaginary arrays and the server checks each payload's
dimensions before summing, keeps serving $\mathbf{W}_{t-1}$ if no valid
statistics arrive, and exports the model in the HELM JSON format. Each client
wraps the HELM module~\cite{mitra2026helm}, where a probe capture fixes the FFT bins
of the $H$ harmonics, and each round captures $N_k=15$ snapshots of 50~ms
and discards them once the statistics are sent. The code runs either on an
edge device at each site Section~\ref{sec:results}, as several
client processes on one host, each polling a different eGauge meter over the
network.

\section{Results and Discussion}\label{sec:results}

\subsection{Setup and Evaluation Protocol}
Two residential sites with eGauge meters ran 30
rounds with $H=10$ and $N_k=15$, giving 899 snapshots over 67~min. For evaluation only, the clients also stored the phasors behind
\eqref{eq:suffstats}. Since the server output depends only on summed
statistics (Remark~1), replaying these records reproduces any server
configuration exactly, so all variants are compared on identical data. Each
model is fitted on rounds $1,\dots,t$ and scored on round $t+1$, and we
report medians over the 29 held-out rounds, with $\lambda=0.3$ and
$\alpha=0.1$ unless noted. Besides $A_I$, we report the harmonic-only
accuracy $A_H$, which applies \eqref{eq:accuracy} to $h\geq2$ and so is not
dominated by the fundamental.

\subsection{Exactness and Communication}
For the live run ($\lambda=1$, $\alpha=0$), the global model returned by
the server agrees with centralized least squares on all 899 pooled
snapshots to a relative error of
$\lVert\mathbf{W}_{\mathrm{fed}}-\mathbf{W}_{\mathrm{cen}}\rVert_F/
\lVert\mathbf{W}_{\mathrm{cen}}\rVert_F = 8.3\times10^{-15}$, confirming
Remark~1 on field data. The condition number of
$\mathbf{C}^{\mathrm{acc}}$ was $1.5\times10^{6}$, but it falls to 68 once
each column is scaled to unit norm. The raw value therefore reflects the
disparity between the intercept, the fundamental voltage (about 85~V), and
the sub-volt harmonic voltages, rather than a lack of identifiability.

\begin{table}[t]\centering
\caption{Next-round validation accuracy, median over 29 rounds (\%)}\label{tab:results}
\footnotesize\setlength{\tabcolsep}{4pt}
\begin{tabular}{lcccc}\toprule
 & \multicolumn{2}{c}{$A_I$} & \multicolumn{2}{c}{$A_H$ ($h\geq2$)} \\ \cmidrule(lr){2-3}\cmidrule(lr){4-5}
Model & Site 1 & Site 2 & Site 1 & Site 2 \\ \midrule
As deployed$^{\ast}$ & 18.4 & $-72.4$ & $-11.5$ & $-2.2$ \\
+ phase alignment & 39.2 & 16.7 & 31.7 & 30.6 \\
+ CT polarity fixed & 72.5 & 73.2 & 51.8 & 56.8 \\
+ per-site $\mathbf{i}_0$ (FED-HELM) & \textbf{80.4} & \textbf{83.6} & 47.0 & 67.6 \\ \midrule
Local only & 77.5 & 84.4 & 61.2 & 69.7 \\
Constant current & 82.4 & 84.6 & 58.5 & 65.7 \\
\bottomrule\end{tabular}\\[2pt]
\parbox{\columnwidth}{\scriptsize $^{\ast}$Pooled $\mathbf{i}_0$, unreferenced phasors, $\lambda=1$, $\alpha=0$. Other rows: $\lambda=0.3$, $\alpha=0.1$.}
\end{table}

\subsection{Corrections Required in the Field}
Table~\ref{tab:results} traces the deployed configuration to the final
model; each step is added to the previous one, and all use $\lambda=0.3$
and $\alpha=0.1$ except the first row. As deployed, with a single shared
$\mathbf{i}_0$ and unreferenced phasors, the model reached a median $A_I$ of
only 18\% at site~1 and was negative at site~2. Inspection of the recorded
data revealed two issues. First, the fundamental voltage angle was uniformly
distributed over $\pm180^\circ$, so the phasors carried no common reference;
applying \eqref{eq:phaseref} raised $A_I$ to 39\% and 17\%. Second, all 450
snapshots at site~2 showed negative fundamental power with a $180^\circ$
shift, indicating a reversed CT polarity, which the site owner confirmed.
Correcting the sign raised $A_I$ to 73\% at both sites. Finally, estimating
a separate base current per site while sharing $\mathbf{Y}$ raised $A_I$ to
80\% and 84\%. All three corrections are made locally at each client and
leave Remark~1 intact.

\begin{figure}[t]
\centering
\includegraphics[width=\columnwidth]{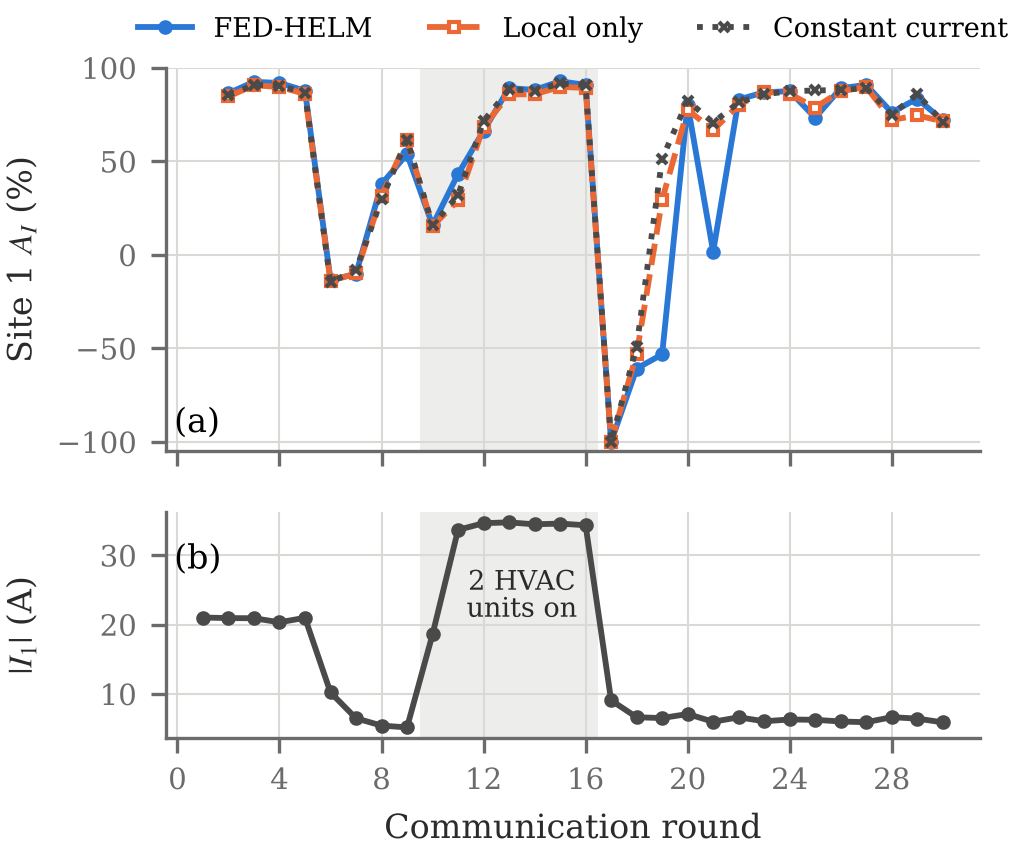}
\caption{Site~1 field run. (a) Next-round validation accuracy $A_I$ of
FED-HELM, local-only, and constant-current models ($\lambda=0.3$); values
below $-100\%$ are clipped. (b) Measured fundamental current. Shading marks
two HVAC units switching on (round~10) and off (round~17).}
\label{fig:hvac}
\end{figure}

\begin{figure}[t]
\centering
\includegraphics[width=\columnwidth]{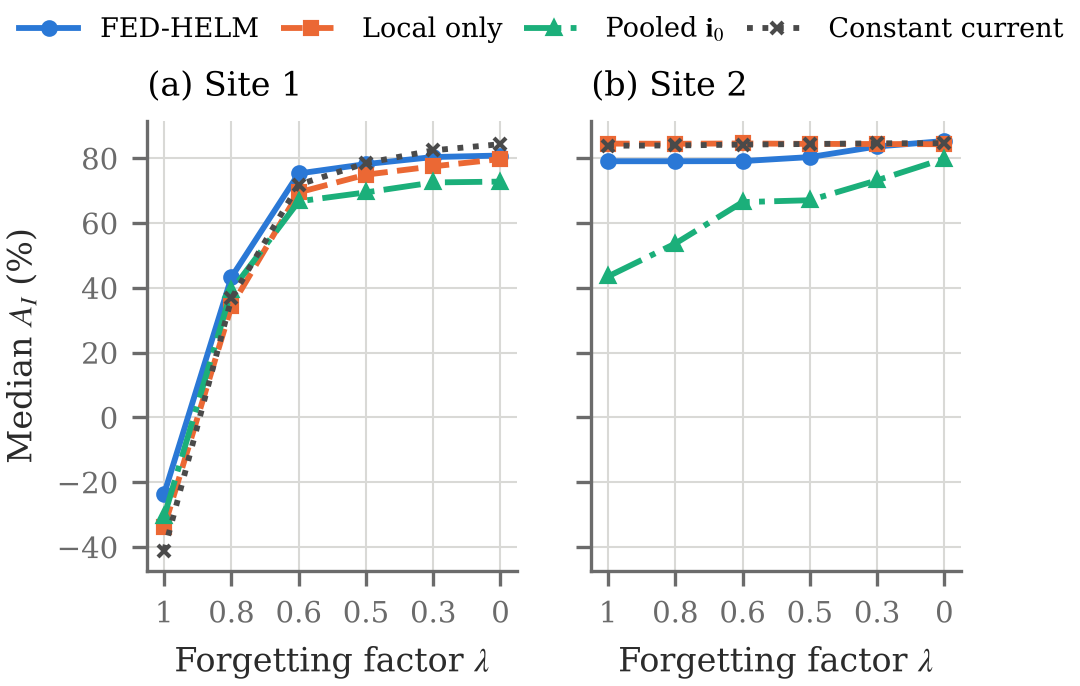}
\caption{Median next-round accuracy AI over 30 rounds versus
forgetting factor $\lambda$ at (a) the switching site and (b) the steady site.}
\label{fig:median}
\end{figure}

\subsection{Load Switching and Memory}
Fig.~\ref{fig:hvac} shows the response at site~1 when two HVAC units
switched on at round~10 and off at round~17. During this interval, the
fundamental current rose from 6 to 34~A and the fifth-harmonic current from
1.1 to 4.1~A, while current THD fell from 39\% to 17\% because the
fundamental grew faster than the harmonics. Every model is inaccurate in
the round immediately after a switch, since it can only learn from earlier
rounds. With $\lambda=0.3$, accuracy
recovered to 89\% within three rounds after switch-on, but the HVAC rounds
continued to bias the estimate for three rounds after switch-off. With
$\lambda=0$, recovery took one to two rounds in both directions. Fig.~\ref{fig:median} shows that a long memory is costly
at the switching site,
where the median $A_I$ of FED-HELM at site~1 is
negative for $\lambda=1$ and exceeds 75\% for $\lambda\leq0.6$, whereas at
the steady site~2 it varies by less than 5 points. These results favor a short memory, or a reset triggered by an
accuracy drop as in HELM~\cite{mitra2026helm}, over long accumulation.

\subsection{Harmonic Fidelity and Baselines}
\begin{figure}[t]
\centering
\includegraphics[width=\columnwidth]{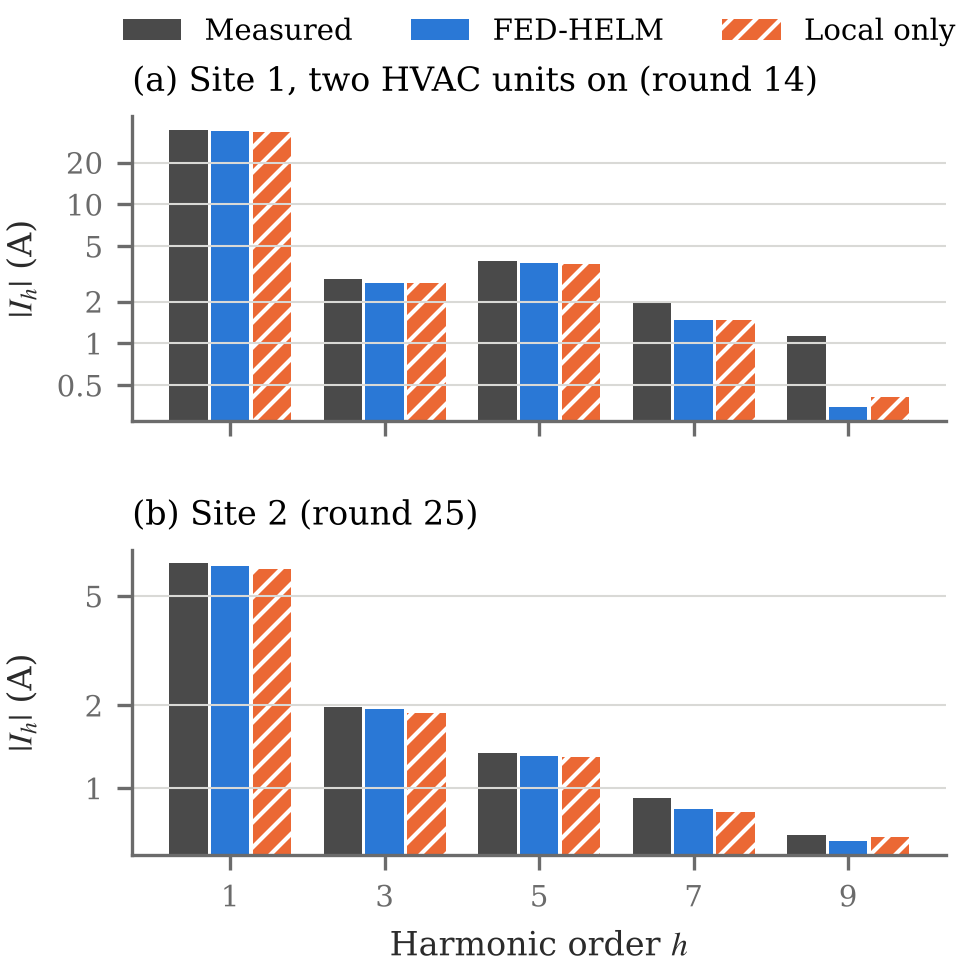}
\caption{Measured and predicted odd-harmonic currents on held-out rounds;
models are fitted on earlier rounds only. Even-order currents are below 1~A
at both sites and are omitted.}
\label{fig:harmonics}
\end{figure}

Fig.~\ref{fig:harmonics} compares measured and predicted odd-harmonic
currents on two steady held-out rounds. At site~1, with both HVAC units
running, FED-HELM tracks $h=1$, 3, and 5 closely ($A_I=88\%$, versus 86\%
for the local-only model) but under-predicts the 7th and 9th harmonics. At
site~2, both models follow all odd harmonics closely (86\% and 84\%). Over
all rounds (Table~\ref{tab:results}), FED-HELM matches the local-only models
on $A_I$ (80\% and 84\%, versus 78\% and 84\%), but trails them on $A_H$ at
site~1 (47\% versus 61\%). This indicates that the two homes have partly
different harmonic coupling, which a single shared $\mathbf{Y}$ cannot
capture.

A constant-current model, which predicts the next round from the recent
mean harmonic currents, achieves comparable accuracy (82\% and 85\%). Over this 67-minute window, the base current carries most of the short-term predictive information, while the voltage-dependent term captures 22\%–42\% of the odd-harmonic current variance at the steady site 2 and 2\%–14\% at site 1, where load switching dominates.
Federation can supply this variation by pooling excitation across many
sites and long periods without moving any waveform data, and the server can
check whether enough has been gathered, without seeing any data, through the
scaled condition number of $\sum_k \mathbf{C}_k$.

\section{Conclusion and Future Work}\label{sec:conclusion}
FED-HELM identifies frequency-coupled harmonic load models across grid-edge
sensors without moving waveform data off the sites. Because FCM
identification is linear least squares, clients share only compact
sufficient statistics, and the server's closed-form solution equals the
centralized estimate in a single round, which a field study on two homes
confirmed to a relative error of $8.3\times10^{-15}$. Per-site base currents,
forgetting, and regularization preserve this exactness and a fixed 3.7~kB
uplink. This matters for three practical reasons. Customer waveforms never leave
the home, and the statistics that do cannot be turned back into individual
measurements. The data each site sends stays the same size no matter how
many homes join or how long they record. And because the server adds up
the statistics instead of averaging separately trained models, as FedAvg
does, the combined voltage variation from all sites goes into one exact
estimate. The field study also showed that phase referencing, CT polarity
checks, per-site base currents, and short memory are needed in practice,
and that over a 67-minute window the shared model performed as well as
models trained at each site.\par
Future work will pursue longer multi-site campaigns to identify
voltage coupling, personalized models that combine the shared FCM with
site-specific corrections, formal privacy through secure aggregation, and
hierarchical federation from homes to transformers and feeders.
\bibliographystyle{IEEEtran}
\bibliography{fedhelm_refs}

\end{document}